\documentclass[a4paper,11pt]{article}
\pdfoutput=1
\usepackage{jcappub}
\makeatletter
\renewcommand{\@fpheader}{}
\makeatother
\usepackage{booktabs}
\newcommand{\escind}{\mathbf{1}_{\mathrm{esc}}}

\title{\boldmath Finite-Domain Positron Transport in {T}ype {I}a {S}upernova Ejecta}

\author[a]{Ronaldo V. Lobato,}
\affiliation[a]{Centro Brasileiro de Pesquisas F\'isicas, Rua Dr. Xavier Sigaud, 150, Rio de Janeiro, 22290-180, Rio de Janeiro, Brazil}

\author[b]{N. G. Kelkar,}
\author[b]{Diego F. Rojas-Gamboa,}
\author[b]{Diego F. Hernandez Porras,}
\affiliation[b]{Departamento de F\'isica, Universidad de Los Andes, Carrera 1 No. 18 A - 10, Bogot\'a 111711, Colombia}

\author[c,d]{and M. Nowakowski}
\affiliation[c]{International Centre for Theoretical Physics South American Institute for Fundamental Research (ICTP-SAIFR), Instituto de F\'isica Te\'orica, Universidade Estadual Paulista (IFT-UNESP), Rua Bento Teobaldo Ferraz 271, Bloco 2, 01140-070 S\~ao Paulo, S\~ao Paulo, Brazil}
\affiliation[d]{Departamento de F\'isica, Universidade Federal de S\~ao Paulo, Unifesp Campus Diadema, Rua S\~ao Nicolau 210, CEP 09913-030, Centro, Diadema -- S\~ao Paulo, Brazil}

\emailAdd{lobato@cbpf.br}

\abstract{
The late-time light curve of a Type Ia supernova tests whether positrons
from cobalt-56 decay remain trapped in the ejecta or escape. We recast
positron escape as a finite-domain transport problem in a homologously
expanding medium, governed by the ratio of stopping column to ejecta column
from injection shell to boundary. Because the ejecta column decreases as
the inverse square of time, this ratio defines a closed-form,
velocity-stratified column-crossing scale. In the baseline W7-like
exponential ejecta, this scale ranges from about 150 days at 10000 km/s to
970 days at the center, spanning 350--550 days across the middle 50\% of
the nickel-56 mass (3100--5600 km/s). It is a snapshot-column scale, not a
strict no-escape boundary; time-dependent trajectories determine the
escaping tail.

Magnetic confinement is described by a phenomenological combing parameter
connecting an imposed tangled-field energy-trapping limit to fixed-pitch
radial streaming. Tracking residual positron energy, including inward paths
crossing the dense central column, gives decline rates of about 0.975 and
1.05 mag per 100 days in the instantaneous positron-deposition
approximation. For the 500-day cohort, the fiducial Chandrasekhar-mass
model releases about 16\% of injected positron kinetic energy. Separate
Chandrasekhar-mass variations reach 21\%, and the sampled lower-mass model
gives 25\%; these reflect the selected structures and transport
prescription, not a general escape bound. The escaping spectrum is softer
than injection, with mean residual energy 0.46 MeV for the 500-day cohort.
Integrating over the nickel-to-cobalt decay chain gives about
$3.7\times10^{52}$ escaping positrons per event with mean energy 0.42 MeV,
providing an ejecta-boundary source for Galactic 511 keV propagation and
annihilation studies.
}
\keywords{supernova dynamics, supernova evolution, cosmic ray theory, magnetic fields}

\begin{document}
\maketitle
\flushbottom

\section{Introduction}
\label{sec:intro}

After the photospheric phase, the luminosity of a Type Ia supernova (SN~Ia) is sustained by the radioactive chain $^{56}\mathrm{Ni}\rightarrow{}^{56}\mathrm{Co}\rightarrow{}^{56}\mathrm{Fe}$. As the ejecta becomes transparent to decay $\gamma$-rays, positron deposition becomes increasingly important \cite{colgate-mckee/1969,arnett/1979,colgate/1980,axelrod/1980,jeffery/1999,ruiz-lapuente/1998,milne/1999,milne/2001}. Optical thinness alone does not make the residual $\gamma$-ray heating negligible relative to the lower-energy positron channel. At later epochs, internal-conversion and Auger electrons from $^{57}\mathrm{Co}$ and $^{55}\mathrm{Fe}$ add heating \cite{seitenzahl/2009}. In the instantaneous positron-only approximation, complete trapping gives the $^{56}\mathrm{Co}$ decline rate, about $0.98\,\mathrm{mag}/100\,\mathrm{d}$, while increasing energy escape steepens it \cite{milne/2001,cappellaro/1997,lair/2006}. Observed declines can also flatten through additional radioactivity, delayed deposition, or wavelength redistribution \cite{sollerman/2004,dimitriadis/2017,shappee/2017,graur/2016,graur/2018a,graur/2018b}. Magnetic topology affects transport: tangled fields can confine particles, whereas ordered fields permit streaming along field lines \cite{jokipii/1966,ruiz-lapuente/1998,penney/2014}. Escaping positrons may contribute to the Galactic $511\,\mathrm{keV}$ signal measured by the Spectrometer (SPI) on the International Gamma-Ray Astrophysics Laboratory (INTEGRAL) \cite{chan-lingenfelter/1993,knodlseder/2005,siegert/2016,prantzos/2011}.

Detailed transport calculations established the connection between field geometry and late-time deposition \cite{milne/1999,milne/2001}, and showed that magnetic morphology can affect infrared line profiles \cite{penney/2014}. Hristov~et~al. coupled explosion magnetohydrodynamics to late-time transport \cite{hristov/2021}. Mera~Evans~et~al. obtained time-integrated positron-number escape fractions from below $0.01\%$ to approximately $6\%$ across their explosion and field models \cite{mera-evans/2022}. These simulations provide numerical benchmarks for prescribed structures and fields. Milne~et~al. explicitly compare the positron stopping range with the overlying column to the ejecta surface as an escape criterion (Section~2.2 of ref.~\cite{milne/1999}). Here we derive a closed-form, shell-dependent column-crossing diagnostic for the adopted homologous structure and connect it to a simplified transport prescription.

A particularly close analytic antecedent is the delayed-deposition treatment of Kushnir and Waxman, who considered trapped $^{56}\mathrm{Co}$ positrons with a finite deposition time $\tau_{\rm dep}$ and showed how late-time light-curve flattening constrains the ejecta density distribution, including the regime $\tau_{\rm dep}\sim\tau_{\rm Co}$ \cite{kushnir-waxman/2020}. A complementary Katz-integral program extracts $\gamma$-ray deposition histories and escape times $t_{0}$ from bolometric light curves, extending the same column-limited homologous-expansion logic across core-collapse and calcium-rich supernovae \cite{sharon-kushnir/2020,sharon-kushnir/2023}. Our finite-domain framing is complementary but distinct: it compares the stopping range with the finite distance to the ejecta boundary in order to decide when magnetic escape can occur, and it follows the residual energy of any escaping positrons.

The purpose of this work is to formulate the finite-column part explicitly and then connect it to magnetic transport. The central dimensionless coordinate is the column ratio
\begin{equation}
    \mathcal R=\frac{\mathcal I(E)}{\Sigma_{\rm out}},
    \qquad
    \Upsilon=\frac{t_{\rm stop}}{t_{\rm dyn}},
    \label{eq:coords_intro}
\end{equation}
where $\mathcal I(E)$ is the collisional stopping column, $\Sigma_{\rm out}$ is the integrated ejecta column from the injection shell to the boundary, $t_{\rm stop}$ is the local slowing time, and $t_{\rm dyn}=\rho/|\dot\rho|$ is the expansion time. Finite-domain transport problems are governed by the competition between microscopic attenuation and the integrated material to the boundary. Similar dimensionless escape criteria appear in radiative transfer, neutron diffusion, and cosmic-ray propagation, where transport is controlled by the ratio of attenuation length to system size. In radiative transfer this role is played by optical depth, while in charged-particle transport it is naturally played by the ratio of stopping column to traversed column. The coordinate $\mathcal R$ is therefore not introduced ad hoc: it is the minimal dimensionless parameter comparing collisional attenuation to the finite ejecta column. The second coordinate $\Upsilon$ checks whether the background can be treated as quasi-static during one slowing trajectory. Together with the magnetic combing parameter $f_{\rm comb}$ introduced below, these variables play the same organizing role that optical depth, compactness, or Reynolds number play in other transport problems: they reduce a model-dependent propagation problem to a small set of dimensionless control parameters.

For a density-proportional stopping law in homologous expansion, $\Sigma_{\rm out}\propto t^{-2}$ and therefore $\mathcal R\propto t^{2}$. The condition $\mathcal R=1$ defines a closed-form instantaneous-column crossing time. In the adopted W7-like exponential density profile with the logistic $^{56}\mathrm{Ni}$ distribution of Magee~et~al., this characteristic time is velocity-stratified: the spectrum-folded values decrease from about $970\,\mathrm{d}$ at the center to $463$, $320$, $221$, and $152\,\mathrm{d}$ at 4000, 6000, 8000, and $10000\,\mathrm{km\,s^{-1}}$, respectively. Because the ejecta continues to expand during a trajectory, this diagnostic is not a strict onset time: the streaming calculation can produce a small escaping tail before the snapshot column reaches the stopping column.

Magnetic topology controls how the finite-column transition is realized. We use a phenomenological combing parameter $f_{\rm comb}\in[0,1]$ to connect two prescribed endpoints: a tangled limit with zero escaped kinetic energy, and radial streaming with a fixed pitch angle. The latter follows the residual energy of both outward and inward trajectories, including passages through the dense core. Holding the pitch angle fixed omits magnetic focusing, mirroring, and pitch-angle scattering. It defines the streaming comparison used here rather than a complete radial-field transport solution. We fold these trajectories over the adopted $^{56}\mathrm{Co}$ spectrum and the nickel distribution.

Residual-energy tracking separates number escape from energy escape, as in earlier Monte~Carlo studies \cite{milne/1999,mera-evans/2022}. With instantaneous deposition, the imposed trapping endpoint gives a decline of $0.97\,\mathrm{mag}/100\,\mathrm{d}$. Fixed-pitch streaming gives about $1.05\,\mathrm{mag}/100\,\mathrm{d}$ near $500\,\mathrm{d}$. SN~2003hv declines at $0.99\pm0.04\,\mathrm{mag}/100\,\mathrm{d}$ \cite{leloudas/2009}, providing a slope benchmark rather than a fit to the full heating budget. The fiducial streaming model releases about $16\%$ of a cohort's kinetic energy at $500\,\mathrm{d}$. Separate Chandrasekhar-mass variations reach about $21\%$, and the sampled lower-mass case gives $25\%$. These results apply to the tested structures and approximations. The residual-energy distribution also gives an ejecta-boundary spectrum for Galactic propagation calculations.

The reduced description has three elements: a finite-domain column ratio, a closed-form shell-dependent column-crossing scale, and its connection to escaped number and residual energy in a specified streaming model. These elements separate the column scaling from the assumed trajectory geometry. The adopted density is a W7-like exponential approximation \cite{nomoto/1984}, rather than the full W7 stratification.

Section~\ref{sec:methods} gives the stopping law, source profile, column diagnostic, and prescribed transport limits. Section~\ref{sec:results} presents the crossing times, decline-rate comparison, structural sensitivity, and boundary spectrum. Section~\ref{subsec:timescales} compares the characteristic timescales and discusses limitations. Section~\ref{sec:conclusions} gives the conclusions.

\section{Transport formulation and numerical method}
\label{sec:methods}

We formulate positron propagation as an initial-value problem in a finite, homologously expanding medium. We specify the lepton stopping law, exponential density, and radioactive source before defining the column-crossing scale. The prescribed streaming and trapping endpoints then give mass-weighted escape fractions and an instantaneous positron-channel decline rate.

\subsection{Relativistic positron stopping power}
\label{subsec:stopping}

We approximate the $^{56}\mathrm{Co}$ positron spectrum by its dominant allowed branch, with endpoint kinetic energy $E_0=1.459\,\mathrm{MeV}$ and characteristic energy $\langle E\rangle\simeq0.63\,\mathrm{MeV}$ \cite{nadyozhin/1994,nndc}. We neglect weaker branches, including a higher-energy endpoint present in the full evaluated decay scheme. The positrons are mildly relativistic: at $0.63\,\mathrm{MeV}$, the Lorentz factor is $\gamma\simeq2.24$ and the dimensionless speed is $\beta\simeq0.89$. We therefore use the relativistic collision stopping power for a unit-charge lepton, rather than a heavy-ion velocity law.

The positron mass collision stopping power is taken in the Rohrlich--Carlson form \cite{rohrlich/1954,berger/1983},
\begin{equation}
    \frac{1}{\rho}\,S_{\rm col}^{+}(E)
    =\frac{2\pi N_{\rm A}r_{e}^{2}m_{e}c^{2}}{\beta^{2}}
     \frac{Z}{A}
     \left[
        \ln\!\frac{\tau^{2}(\tau+2)}{2\,(I/m_{e}c^{2})^{2}}
        +F^{+}(\tau)-\delta
     \right],
    \label{eq:Scol}
\end{equation}
where $E$ is kinetic energy, $\tau=E/m_{e}c^{2}$, $I$ is the mean excitation energy, and $\delta$ is the density-effect correction. Here $N_{\rm A}$ is Avogadro's constant, $r_e$ is the classical electron radius, $m_e$ is the electron mass, $c$ is the speed of light, and $Z/A$ is the target charge-to-mass ratio in the usual mass-stopping-power convention. We use centimeter--gram--second (CGS) units for density, length, and time, and MeV for kinetic energy. The close collision term specific to positrons (distinguishable Bhabha scattering, no exchange) is
\begin{equation}
    F^{+}(\tau)=2\ln2-\frac{\beta^{2}}{12}
    \left[
       23+\frac{14}{\tau+2}+\frac{10}{(\tau+2)^{2}}+\frac{4}{(\tau+2)^{3}}
    \right].
    \label{eq:Fplus}
\end{equation}
Throughout, the positron speed at kinetic energy $E$ is
\begin{equation}
 v(E)=c\,\beta(E),\qquad
 \beta(E)=\frac{\sqrt{\tau(\tau+2)}}{\tau+1},\qquad
 \tau=\frac{E}{m_ec^2}.
\end{equation}
The prefactor evaluates to $2\pi N_{\rm A}r_{e}^{2}m_{e}c^{2}=0.153537\,\mathrm{MeV\,cm^{2}\,g^{-1}}$, matching the standard value, and for iron-group material we adopt $Z/A=26/56$ and $I=286\,\mathrm{eV}$. At $E=0.63\,\mathrm{MeV}$ Eq.~\eqref{eq:Scol} gives $S_{\rm col}/\rho=1.37\,\mathrm{MeV\,cm^{2}\,g^{-1}}$, consistent with the tabulated positron stopping powers \cite{berger/1983} and the stopping-power standard of the International Commission on Radiation Units and Measurements (ICRU) \cite{icru/1984}.

Two simplifications enter the adopted stopping law. First, we neglect the Sternheimer density-effect correction $\delta$ in the dilute nebular ejecta \cite{sternheimer/1952,icru/1984}. The plasma energy is $\hbar\omega_p$, where $\omega_p=(4\pi n_e e^2/m_e)^{1/2}$ in Gaussian CGS units, $n_e$ is electron number density, and $e$ is the elementary charge. For $n_e=10^8$--$10^{10}\,\mathrm{cm^{-3}}$, $\hbar\omega_p/I$ is of order $10^{-8}$ or smaller. This dilute limit motivates setting $\delta=0$; it does not remove the dependence of collisional losses on ionization state.

Second, we include bremsstrahlung with the approximate prescription $S_{\rm rad}/S_{\rm col}=0.95\,Z(E+m_ec^2)/(800\,\mathrm{MeV})$. The factor 0.95 represents a fixed reduction for positrons; this prescription is an approximation to radiative stopping \cite{berger/1983}. At $E=0.63\,\mathrm{MeV}$ it contributes about $3.4\%$ of the total stopping power and shortens the stopping column by about $2.6\%$. We terminate transport at $E_{\rm floor}=1\,\mathrm{keV}$ and assign the remaining kinetic energy to local deposition. Shell corrections and the detailed low-energy stopping law are not resolved by this prescription.

The total density-independent kernel is
\begin{equation}
    f(E)=\frac{1}{\rho}\bigl[S_{\rm col}^{+}(E)+S_{\rm rad}(E)\bigr],
    \label{eq:fE}
\end{equation}
so that the stopping power factorizes as $S(E,v,t)=\rho(v,t)\,f(E)$ for the fixed-composition kernel adopted here. We use an iron-group, low-ionization approximation with fixed $I$ and $Z/A$; free-electron stopping and a self-consistent ionization history are not included. The density factorization makes the range coordinate analytically tractable. It need not hold with a density-dependent Coulomb logarithm or evolving ionization state.

\subsection{Stratified ejecta and source injection}
\label{subsec:ejecta}
SN~Ia ejecta expand homologously with a density profile that is well described by an exponential in velocity \cite{jeffery/1999,stritzinger/2006},
\begin{equation}
    \rho(v,t)=\rho_{c}(t)\,e^{-v/v_{e}},
    \qquad
    \rho_{c}(t)=\rho_{c,0}\left(\frac{t_{\rm ref}}{t}\right)^{3},
    \label{eq:rho_exp}
\end{equation}
where $t_{\rm ref}$ is an arbitrary density-reference epoch; only the product $\rho_{c,0}t_{\rm ref}^{3}$ enters. The e-folding velocity is $v_{e}\simeq2700\,\mathrm{km\,s^{-1}}$ for the W7 Chandrasekhar-mass deflagration model \cite{nomoto/1984,iwamoto/1999}. We define the running velocity integral
\begin{equation}
    \mathcal I_v(v)=\int_0^v v'^2 e^{-v'/v_e}\,dv',
    \label{eq:Iv_running}
\end{equation}
and its boundary value $\mathcal I_v\equiv\mathcal I_v(v_{\max})$. The central normalization is fixed by the total ejecta mass,
\begin{equation}
    M_{\rm ej}=4\pi\rho_{c,0}t_{\rm ref}^{3}\,\mathcal I_{v},
    \label{eq:mass_norm}
\end{equation}
which is analytic. We adopt $M_{\rm ej}=1.4\,M_{\odot}$ and
$v_{\max}=30000\,\mathrm{km\,s^{-1}}$.

Positrons are not born at the center but in the $^{56}\mathrm{Ni}$ shell. We use the monotonic logistic $^{56}\mathrm{Ni}$ distribution of Magee~et~al.~\cite{magee/2020},
\begin{equation}
    X_{\rm Ni}(m)=\frac{1}{\exp\!\bigl(s\,[m-m_0]/M_{\odot}\bigr)+1},
    \label{eq:XNi}
\end{equation}
expressed as a function of velocity through the enclosed mass coordinate
\begin{equation}
m(<v)=M_{\rm ej}\,\mathcal I_{v}(v)/\mathcal I_{v}(v_{\max}),
\end{equation}
with midpoint parameter $m_0=0.6\,M_{\odot}$ and dimensionless sharpness $s=9.7$. The actual nickel mass is $M_{\rm Ni}^{\rm tot}=\int_0^{M_{\rm ej}}X_{\rm Ni}(m)\,dm$, which is $0.6003\,M_{\odot}$ for the fiducial parameters. The distinction between $m_0$ and total nickel mass matters for broad profiles. For the fiducial profile, $X_{\rm Ni}\simeq1$ in the core and falls steeply above $\sim6000\,\mathrm{km\,s^{-1}}$. This is a prescribed source distribution, rather than a fit to an individual supernova. The inner structure is model dependent; nebular modelling of SN~2003hv favours a reduced inner density relative to W7 \cite{mazzali/2011}.

The injection rate follows the $^{56}\mathrm{Co}$ decay, $\dot N(t)\propto e^{-t/\tau_{\rm Co}}$ with mean lifetime $\tau_{\rm Co}=111.4\,\mathrm{d}$, and the kinetic-energy spectrum is the allowed $\beta^{+}$ Fermi shape \cite{fermi/1934,nadyozhin/1994},
\begin{equation}
    N(E)\propto F(Z_{d},E)\,p\,E_{\rm tot}\,(E_{0}-E)^{2},
    \label{eq:beta_spectrum}
\end{equation}
where $p=p_{\rm phys}/(m_ec)=\sqrt{\tau(\tau+2)}$ is dimensionless momentum, $E_{\rm tot}=1+\tau$ is total energy in units of $m_ec^2$, and $F(Z_d,E)$ is the Fermi (Coulomb) function for daughter charge $Z_d=26$. Coulomb repulsion suppresses the low-energy part of the spectrum. The adopted shape has mean kinetic energy $0.636\,\mathrm{MeV}$; the characteristic decay energy is about $0.63\,\mathrm{MeV}$ \cite{nadyozhin/1994}.

\subsection{Collisional coordinates and crossing time}
\label{subsec:collisional}

For a positron injected with kinetic energy $E$ at time $t$, define the density-independent stopping column
\begin{equation}
    \mathcal I(E)=\int_{E_{\rm floor}}^{E}\frac{dE'}{f(E')}.
    \label{eq:Rstop}
\end{equation}
It has dimensions of surface density. At $E=0.632\,\mathrm{MeV}$ and at the adopted endpoint $E_0=1.459\,\mathrm{MeV}$, $\mathcal I=0.336$ and $0.931\,\mathrm{g\,cm^{-2}}$, respectively. Evaluating the same kernel at the numerical spectrum mean, $0.636\,\mathrm{MeV}$, gives $\mathcal I\simeq0.339\,\mathrm{g\,cm^{-2}}$.

In a stratified ejecta, the relevant finite-domain quantity is the integrated column rather than the local-density stopping length. The instantaneous radial column from an injection shell $v_{\rm inj}$ to the outer boundary is
\begin{equation}
    \Sigma_{\rm out}(v_{\rm inj},t)
    =\int_{v_{\rm inj}t}^{v_{\max}t}
       \rho\!\left(\frac{r}{t},t\right)dr
    =\frac{\rho_{c,0}t_{\rm ref}^{3}v_e}{t^2}
      \left(e^{-v_{\rm inj}/v_e}-e^{-v_{\max}/v_e}\right).
    \label{eq:Sigma_out}
\end{equation}
We therefore define the column coordinate
\begin{equation}
    \mathcal R(E,v_{\rm inj},t)
    =\frac{\mathcal I(E)}{\Sigma_{\rm out}(v_{\rm inj},t)}
    =\frac{\mathcal I(E)t^2}
    {\rho_{c,0}t_{\rm ref}^{3}v_e
      \left(e^{-v_{\rm inj}/v_e}-e^{-v_{\max}/v_e}\right)}
    \equiv K_{\mathcal R}t^2.
    \label{eq:Rcoord}
\end{equation}
Every radial ejecta column scales as $t^{-2}$, which gives the $t^2$ dependence above. The crossing time defined by $\mathcal R=1$ is
\begin{equation}
    t_{\rm cross}(E,v_{\rm inj})
    =\left[
        \frac{\rho_{c,0}t_{\rm ref}^{3}v_e
        \left(e^{-v_{\rm inj}/v_e}-e^{-v_{\max}/v_e}\right)}
        {\mathcal I(E)}
     \right]^{1/2}.
    \label{eq:tcross}
\end{equation}
The values reported below are the number-weighted spectrum average
\begin{equation}
    \langle t_{\rm cross}\rangle(v_{\rm inj})
    =\frac{\displaystyle\int_{E_{\min}}^{E_0}
       N(E)t_{\rm cross}(E,v_{\rm inj})\,dE}
      {\displaystyle\int_{E_{\min}}^{E_0}N(E)\,dE},
    \label{eq:tcross_folded}
\end{equation}
where $E_{\min}=20\,\mathrm{keV}$ is the lower injection-energy cutoff used in the numerical folding. It is distinct from $E_{\rm floor}=1\,\mathrm{keV}$, the termination threshold in the stopping integral. The denominator normalizes the retained injection spectrum. The ideal physical spectrum extends to zero kinetic energy; its truncated numerical counterpart is used consistently below.

The expansion coordinate $\Upsilon=t_{\rm stop}/t_{\rm dyn}$ provides a local estimate of the importance of background evolution. We estimate $t_{\rm stop}=\mathcal I(E)/[\rho(v_{\rm inj},t)v(E)]$ using the initial positron speed, and take $t_{\rm dyn}=\rho/|\dot\rho|=t/3$ along a homologously expanding shell. The range divided by initial speed is a diagnostic estimate, rather than the exact slowing time, which also depends on the decrease in speed during stopping.

For fixed $v_{\rm inj}/v_e$ and $v_{\max}/v_e$, $\mathcal I_v(v_{\max})\propto v_e^3$ and $\rho_{c,0}t_{\rm ref}^3\propto M_{\rm ej}/v_e^3$; hence $t_{\rm cross}\propto(M_{\rm ej}/v_e^2)^{1/2}$. This scaling is conditional on holding the dimensionless velocity structure fixed.

Equation~\eqref{eq:tcross} is an instantaneous-column diagnostic, not a strict no-escape theorem. During a finite flight, the density continues to fall, and the outer boundary recedes; the full streaming integration below therefore decides escape and can yield a low-probability escaping tail before $\langle t_{\rm cross}\rangle$. The coordinate identifies the characteristic epoch at which the outward column becomes comparable to the stopping column, while magnetic topology and pitch angle determine how that transition is realized.

The transition also depends on launch conditions. The outward endpoint trajectory, with $E=E_0$ and $\mu=1$, begins to escape at an injection epoch of about $463\,\mathrm{d}$ at the center and $153\,\mathrm{d}$ at $6000\,\mathrm{km\,s^{-1}}$ in the fiducial model. These trajectory-specific epochs differ from the spectrum-averaged snapshot crossing time. They do not define a positive global onset: the logistic source extends arbitrarily close to the outer boundary, where the column and flight distance tend to zero.

\subsection{Magnetic escape: prescribed trapping and fixed-pitch streaming}
\label{subsec:magnetic}

For a $0.63\,\mathrm{MeV}$ positron the Larmor radius is $r_L=\gamma m_ev_\perp c/(eB)\sim3\times10^9\,\mathrm{cm}$ at $B=1\,\mu\mathrm{G}$, where $v_\perp$ is the velocity perpendicular to the magnetic field. This is much smaller than a representative ejecta radius of $3\times10^{16}\,\mathrm{cm}$. A small Larmor radius establishes magnetization but does not alone determine confinement, which also depends on field coherence and scattering \cite{jokipii/1966}. We prescribe $f_{\rm comb}=0$ as a tangled trapping endpoint and $f_{\rm comb}=1$ as a fixed-pitch radial-streaming endpoint.

For the tangled endpoint, we use the schematic number-escape efficiency
\begin{equation}
    \eta_{\rm tan}=\exp\!\left(-\frac{1}{\mathcal R}\right),
    \label{eq:eta_tan}
\end{equation}
which tends to zero when the outward column exceeds the stopping column and tends to one in the opposite limit. We impose zero escaped kinetic energy for this endpoint. This is a trapping prescription for the energy budget, rather than a derived diffusion solution.

Equation~\eqref{eq:eta_tan} is a one-zone closure; no diffusion coefficient or field-coherence length is derived. Its shape affects only the schematic tangled number fraction, which is not used for the principal results. The energy-escape fractions follow from streaming, and the tangled decline rate follows from the imposed instantaneous trapping construction.

When the field is radial, the positron streams along the field line at parallel speed $v_{\parallel}=\mu v$, with $\mu=\cos\theta$ the pitch-angle cosine, and escapes when it reaches the boundary carrying its residual energy. We integrate the trajectory in path length using the homologous velocity coordinate $x=r/t$. The positron velocity is measured relative to the local ejecta, so $dr/dt=x+\mu v$ for an outward trajectory; consequently, the bulk-advection terms cancel from $d(r/t)/dt$, giving
\begin{equation}
    \frac{dE}{d\ell}=-\rho\!\left(\tfrac{r}{t},t\right)f(E),
    \qquad
    \frac{dx}{d\ell}=\frac{\mu}{t},
    \qquad
    \frac{dt}{d\ell}=\frac{1}{v(E)},
    \label{eq:stream_traj}
\end{equation}
with the local density evaluated at $x$ and the boundary fixed at $x=v_{\max}$. For inward motion, the sign of $dx/d\ell$ is reversed until the trajectory crosses the center. The positron escapes if it reaches $x\ge v_{\max}$ with $E>E_{\rm floor}$, in which case its residual energy $E_{\rm res}$ is recorded; otherwise it deposits locally. Because $\rho\propto t^{-3}$, the deposition rate falls during the flight, so streaming wins progressively earlier than the range criterion would suggest, and escaping positrons carry a substantial fraction of their energy at birth.

Since emission is isotropic, half the positrons are launched inward ($\mu<0$). In the fixed-pitch model, an inward positron travels toward the center, crosses the core, and streams outward on the far side. We reverse the sign of $dx/d\ell$ at $x=0$. This continuation is a geometrical prescription; magnetic mirroring in a converging radial field is not included. The positive path column from the injection shell through the center to the far boundary is
\begin{equation}
 \begin{aligned}
 \Sigma_{\rm in\rightarrow far}(t)
 &=\int_0^{v_{\rm inj}t}\rho(r/t,t)\,dr
  +\int_0^{v_{\max}t}\rho(r/t,t)\,dr
 \\
 &=\frac{\rho_{c,0}t_{\rm ref}^3v_e}{t^2}
  \left[2-e^{-v_{\rm inj}/v_e}-e^{-v_{\max}/v_e}\right].
 \end{aligned}
 \label{eq:Sigma_core}
\end{equation}
At $v_{\rm inj}=6000\,\mathrm{km\,s^{-1}}$ and $700\,\mathrm{d}$ this column is $0.79\,\mathrm{g\,cm^{-2}}$, exceeding twice the stopping column of a representative $0.632\,\mathrm{MeV}$ positron. At that epoch, escape through the core is therefore restricted mainly to the high-energy tail. This is a snapshot comparison; the density also falls during a trajectory.

At fixed injection conditions, we average over an isotropic pitch-angle distribution (uniform in $\mu$ over the full sphere, combining the outward streaming and inward core-crossing trajectories). For an escape indicator $\escind(\mu)$  equal to one for escape above the terminal threshold and zero otherwise, and trajectory-level residual energy $E_{\rm res}(\mu)$, the streaming number probability and unconditional escaped-energy fraction are
\begin{align}
     P_{\rm stream}(E,v,t)
     &=\frac12\int_{-1}^{1} \escind (\mu)\,d\mu,
     \label{eq:def_Pstream}\\
     q_{\rm stream}(E,v,t)
     &=\frac12\int_{-1}^{1}\escind(\mu)
           \frac{E_{\rm res}(\mu)}{E}\,d\mu.
     \label{eq:def_qstream}
\end{align}
The second expression is deliberately normalized over all launch directions, not only the escaping subset. The escape-conditional mean residual fraction is $q_{\rm stream}/P_{\rm stream}$ when $P_{\rm stream}>0$. The combined single-shell escape probability and escaped-energy fraction interpolate between the two limits,
\begin{align}
    P_{\rm esc}
    &=f_{\rm comb}\,P_{\rm stream}+(1-f_{\rm comb})\,\eta_{\rm tan},
    \label{eq:Pesc}\\
    f_{E}^{\rm esc}
    &=f_{\rm comb}\,q_{\rm stream},
    \label{eq:fEesc}
\end{align}
the energy term receives no contribution from the tangled limit by construction.

\subsection{Mass-weighting and light-curve slope}
\label{subsec:massweight}

The observable escape and energy budgets are mass-weighted over the $^{56}\mathrm{Ni}$ distribution and spectrum-folded over the $\beta^{+}$ spectrum. Each velocity shell is weighted by the $^{56}\mathrm{Ni}$ mass it contains, $w(v)\propto v^{2}e^{-v/v_{e}}\,X_{\rm Ni}(v)$, and the number- and energy-escape fractions are
\begin{align}
    P_{\rm esc}(t)&=\frac{\int dv\,w(v)\int dE\,\phi(E)\,P_{\rm esc}(E,v,t)}
                        {\int dv\,w(v)\int dE\,\phi(E)},
    \nonumber\\[1ex]
    f_{E}^{\rm esc}(t)&=\frac{\int dv\,w(v)\int dE\,\phi(E)\,E\,f_{E}^{\rm esc}(E,v,t)}
                            {\int dv\,w(v)\int dE\,\phi(E)\,E},
    \label{eq:massweight}
\end{align}
with
\begin{equation}
 \phi(E)=\frac{N(E)}{\int_{E_{\min}}^{E_0}N(E')\,dE'},
 \qquad \int_{E_{\min}}^{E_0}\phi(E)\,dE=1,
 \label{eq:phi_def}
\end{equation}
the truncated, normalized $\beta^{+}$ spectrum for $E_{\min}\le E\le E_0$, with $N(E)$ defined in Eq.~\eqref{eq:beta_spectrum}. The fraction $f_{E}^{\rm dep}=1-f_{E}^{\rm esc}$ measures kinetic energy removed from the positrons, including radiative losses. It is a heating proxy only with the additional assumption that bremsstrahlung photons are absorbed locally. We adopt this assumption for the instantaneous luminosity calculation; escape of secondary photons is not calculated.
% BEGIN generated fixed-pitch-quadrature
The cohort quadrature uses 80 midpoint quantiles of the complete $^{56}\mathrm{Ni}$ velocity distribution, 80 injection-energy points, and 64 midpoint values of $|\mu|$ in each hemisphere. The quantile nodes have equal population weight, and the injection-energy weights use normalized trapezoidal quadrature with the $20\,\mathrm{keV}$ lower endpoint included explicitly. The decay-integrated boundary source uses 320 source quantiles, 40 energy points, and 32 pitch values per hemisphere on the refined injection-epoch grid. Injection energies below $20\,\mathrm{keV}$ are omitted and the remaining spectrum is renormalized; this cutoff is distinct from the $1\,\mathrm{keV}$ terminal stopping floor. The tabulated cohort fractions are rounded to two decimal places, consistent with the percent-level numerical accuracy.
% END generated fixed-pitch-quadrature

With instantaneous deposition, the positron luminosity satisfies $L(t)\propto\dot E_{\rm inj}(t)\,f_E^{\rm dep}(t)$. Here $\dot E_{\rm inj}\propto e^{-t/\tau_{\rm Co}}$ is the positron energy-injection rate. This expression isolates the $^{56}\mathrm{Co}$ positron channel. Internal-conversion and Auger electrons and longer-lived radioactivities add deposited power \cite{seitenzahl/2009}. At very late times, freeze-out and wavelength redistribution also complicate the conversion to observed-band luminosity \cite{kerzendorf/2017}. The corresponding decline rate is
\begin{equation}
    \frac{dm}{dt}\Big|_{100\,\mathrm{d}}
    =\frac{2.5}{\ln10}
     \left(\frac{1}{\tau_{\rm Co}}
           -\frac{d\ln f_{E}^{\rm dep}}{dt}\right)\times100\,\mathrm{d},
    \label{eq:slope}
\end{equation}
the first term being the pure $^{56}\mathrm{Co}$ trapping rate ($0.975\,\mathrm{mag}/100\,\mathrm{d}$ for our constants, matching the canonical $0.98$) and the second, the escape-induced steepening. Equation~\eqref{eq:slope} provides a reference for comparisons with observed late-time decline rates. It should be distinguished from the delayed-deposition light-curve kernel of Kushnir and Waxman~\cite{kushnir-waxman/2020}: in their trapped-ejecta limit, a finite $\tau_{\rm dep}$ redistributes deposited energy in time and can flatten the light curve when $\tau_{\rm dep}$ approaches $\tau_{\rm Co}$, whereas here $f_{E}^{\rm dep}(t)$ is the finite-domain retained energy fraction and the logarithmic derivative measures escape-induced steepening. It is also distinct from the Katz-integral $\gamma$-ray deposition histories used to infer photon escape times $t_{0}$ from observed bolometric light curves \cite{sharon-kushnir/2020,sharon-kushnir/2023}: those analyses calibrate the optically thinning $\gamma$-ray column, while Eq.~\eqref{eq:slope} isolates the positron energy retained after finite-domain charged-particle transport.

Within the instantaneous-deposition approximation, the calculated escaped fraction is non-decreasing. The logarithmic derivative of the deposited fraction is therefore non-positive, and Eq.~\eqref{eq:slope} implies
\begin{equation}
     \frac{dm}{dt}\geq
     \frac{2.5}{\tau_{\rm Co}\ln 10}\times100\,\mathrm{d}
     =0.975\,\mathrm{mag}/100\,\mathrm{d}.
     \label{eq:dmdt_bound}
\end{equation}
This floor applies only to the positron-only instantaneous-deposition model. Finite deposition delays, additional radioactivities, freeze-out, or wavelength redistribution can flatten an observed light curve without violating it.

% BEGIN generated fixed-pitch-integrator
The deterministic streaming calculation uses the stopping-column coordinate $\mathcal I(E)=\int_{E_{\rm floor}}^E dE'/f(E')$ of Eq.~\eqref{eq:Rstop} and positive homologous path distance. An exponential density update evaluated at the midpoint positron speed advances each step while preserving positive density; the step is bounded by the predicted fractional energy loss and spatial stride. Inward paths are split at the center and continued outward. Stopping is determined from the accepted full state. Stochastic pitch-angle scattering, field-line wandering, and explicit gyro-motion are not modeled; in such extensions $\mathcal R$, $\Upsilon$, and the combing parameter remain useful reduced coordinates.
% END generated fixed-pitch-integrator

\section{Results}
\label{sec:results}
We apply the column diagnostic and the prescribed transport limits to the baseline W7-like exponential ejecta and the separate structural variations specified below. Reported epochs are measured from explosion. A fraction indexed by an epoch refers to particles injected at that epoch, with escape assessed along their subsequent trajectories.

\subsection{Collisional crossing and its stratification}
\label{subsec:res_crossing}

\begin{figure}
\centering
\includegraphics[width=0.8\textwidth]{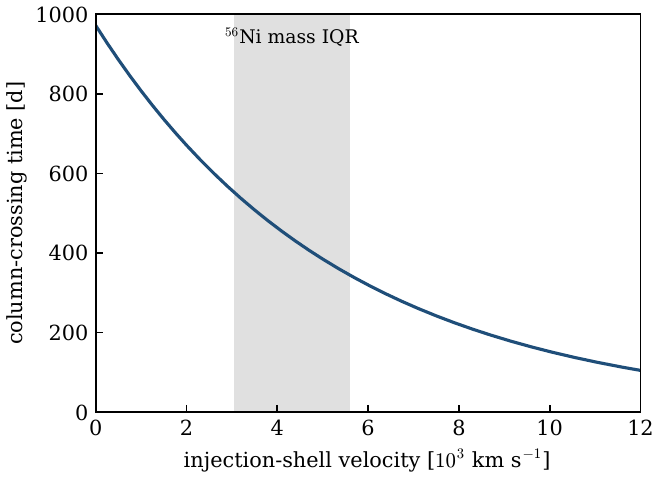}
\caption{Velocity-stratified instantaneous-column crossing time for the fiducial ejecta. The outer $^{56}\mathrm{Ni}$ shells reach $\mathcal R=1$ first, while denser inner shells reach column parity later.}
\label{fig:crossing}
\end{figure}

For the fiducial stratified ejecta ($M_{\rm ej}=1.4\,M_{\odot}$, $v_{e}=2700\,\mathrm{km\,s^{-1}}$), the spectrum-folded collisional crossing time~\eqref{eq:tcross_folded} is strongly velocity-stratified across the $^{56}\mathrm{Ni}$ shell, as summarized in Table~\ref{tab:tcross}. Positrons born in the fast outer shells cross first, while the dense core reaches column parity much later. {The mass-weighted $^{56}\mathrm{Ni}$ distribution $w(v)\propto v^{2}e^{-v/v_e}X_{\rm Ni}(v)$ peaks near $4400\,\mathrm{km\,s^{-1}}$, with median $4300\,\mathrm{km\,s^{-1}}$ and interquartile range $3100$--$5600\,\mathrm{km\,s^{-1}}$; the corresponding characteristic crossing times are approximately $350$--$550\,\mathrm{d}$, with $\simeq435\,\mathrm{d}$ at the median shell.} Figure~\ref{fig:crossing} shows the same outside-in crossing sequence that is tabulated.

\begin{table}
\centering
\caption{Spectrum-folded instantaneous-column crossing time $\langle t_{\rm cross}\rangle$ (Eq.~\eqref{eq:tcross_folded}) as a function of injection-shell velocity for the   baseline W7-like exponential ejecta. The crossing marks equality between stopping and outward ejecta columns; it is not a strict no-escape boundary for the time-dependent trajectories.}
\label{tab:tcross}
\begin{tabular}{cc}
\toprule
$v_{\rm inj}$ [km\,s$^{-1}$] & $\langle t_{\rm cross} \rangle$[d] \\
\midrule
% BEGIN generated crossing-table
4000 & 463 \\
6000 & 320 \\
8000 & 221 \\
10000 & 152 \\
% END generated crossing-table
\bottomrule
\end{tabular}
\end{table}

The stratification is a specific prediction of the finite-domain picture that a one-zone model cannot make: column transparency develops from the outside in rather than at a single epoch. The full streaming calculation smooths this sequence further because the ejecta evolves during each flight and because pitch angle changes the traversed path.

\subsection{Benchmark comparison in the decline rate}
\label{subsec:res_benchmark}

Table~\ref{tab:benchmark} gives the mass-weighted decline rate in the instantaneous-deposition approximation. The imposed zero-energy-escape endpoint gives $0.975\,\mathrm{mag}/100\,\mathrm{d}$, while fixed-pitch streaming gives about $1.05\,\mathrm{mag}/100\,\mathrm{d}$ near $500\,\mathrm{d}$. The trapping slope is consistent with SN~2003hv's $0.99\pm0.04\,\mathrm{mag}/100\,\mathrm{d}$ over phases $+300$ to $+700\,\mathrm{d}$ \cite{leloudas/2009}. These observed phases are relative to maximum light, unlike the model's time since explosion. SN~2000cx also admits substantial trapping once its near-infrared contribution is included \cite{sollerman/2004}. At much later epochs, SN~2011fe photometry requires additional radioactive contributions \cite{tucker/2022}. Thus the slope comparison is a positron-channel benchmark, rather than a measurement of magnetic topology: residual $\gamma$-ray heating, finite deposition delays, additional isotopes, and spectral redistribution must enter a quantitative fit to observed luminosity \cite{cappellaro/1997,kerzendorf/2017,fransson-jerkstrand/2015,dimitriadis/2017}.

\begin{figure}[t]
\centering
\includegraphics[width=0.8\textwidth]{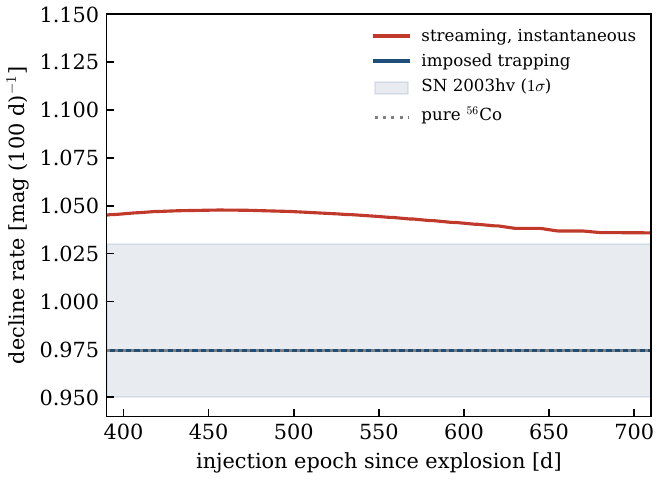}
\caption{Positron-channel decline rates in the instantaneous-deposition approximation. The imposed trapping endpoint follows the pure $^{56}\mathrm{Co}$ rate; fixed-pitch streaming gives modest steepening. The shaded band is the measured SN~2003hv slope with its quoted uncertainty \cite{leloudas/2009}, shown as a reference rather than a fit to the full observed heating. Model time is measured from explosion.}
\label{fig:decline-rate}
\end{figure}

\begin{table}
\centering
\caption{Mass-weighted instantaneous positron-channel decline rate~\eqref{eq:slope} near $500\,\mathrm{d}$, with the escape fractions of the cohort injected at that epoch. The endpoints are imposed energy trapping and fixed-pitch streaming. The pure $^{56}\mathrm{Co}$ trapping rate is $0.975\,\mathrm{mag}/100\,\mathrm{d}$.}
\label{tab:benchmark}
\begin{tabular}{lccc}
\toprule
Field limit & $dm/dt$ [mag/100\,d] & $P_{\rm esc}$ & $f_{E}^{\rm esc}$ \\
\midrule
% BEGIN generated benchmark-table
Tangled ($f_{\rm comb}=0$) & 0.975 & schematic; not used & 0 \\
Combed ($f_{\rm comb}=1$) & 1.05 & $0.21$ & $0.16$ \\
% END generated benchmark-table
\bottomrule
\end{tabular}
\end{table}

\begin{figure}[t]
\centering
\includegraphics[width=0.8\textwidth]{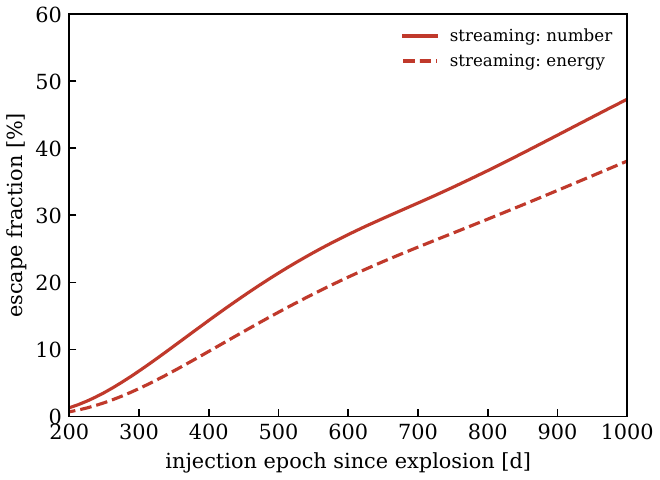}
\caption{Mass-weighted fixed-pitch streaming number- and energy-escape fractions from Eq.~\eqref{eq:massweight}. The horizontal coordinate is injection epoch: each point follows that cohort to its subsequent escape or stopping. These curves are not cumulative escape fractions by the displayed epoch. The energy fraction enters the instantaneous positron-channel luminosity approximation.}
\label{fig:escape-fractions}
\end{figure}

The fixed-pitch number- and energy-escape fractions are shown in Figure~\ref{fig:escape-fractions}. We do not plot the tangled number fraction because $\eta_{\rm tan}$ is only a closure and the tangled endpoint carries zero escaped energy by construction.

\subsection{Positron energy escape in the baseline model}
\label{subsec:res_bound}

For the baseline fixed-pitch streaming model, the cohort injected at $500\,\mathrm{d}$ releases $f_E^{\rm esc}\simeq0.16$ of its kinetic energy. The escaped fraction increases at later injection epochs. A large part of the nickel source lies in the dense inner ejecta, and inward trajectories encounter the central column discussed above. This suppresses escape within the chosen trajectory prescription. The resulting instantaneous positron-channel decline is modest; an optical decline steeper than this does not by itself require greater escape, because flux can move to other wavelengths \cite{axelrod/1980,fransson-jerkstrand/2015}. The central-column argument explains the result but does not prove an upper bound once the trajectory geometry or source structure is changed.

\subsection{Sensitivity to separate structural variations}
\label{subsec:res_sensitivity}

We vary one structural parameter at a time around the baseline model, keeping the others fixed: the logistic sharpness $s$, its midpoint $m_0$, the ejecta mass $M_{\rm ej}$, and the exponential velocity $v_e$. Table~\ref{tab:sensitivity} gives the fixed-pitch streaming energy fraction for the $500\,\mathrm{d}$ injection cohort. The largest value among the Chandrasekhar-mass rows is about $0.21$, for the broad source with $s=3$. The sampled $1.0\,M_\odot$ model gives $0.25$. These are separate parameter variations and do not establish a ceiling when parameters vary jointly. The conditional scaling $t_{\rm cross}\propto(M_{\rm ej}/v_e^2)^{1/2}$ explains why reducing mass at fixed dimensionless structure lowers the column-crossing time. Actual sub-Chandrasekhar explosion models also change composition and structure \cite{sim/2010,shen-bildsten/2014}.

\begin{table}[t]
\centering
\caption{Separate structural variations of the fixed-pitch streaming energy-escape fraction for the $500\,\mathrm{d}$ injection cohort. Each block varies one parameter about $M_{\rm ej}=1.4\,M_\odot$, $v_e=2700\,\mathrm{km\,s^{-1}}$, $m_0=0.6\,M_\odot$, and $s=9.7$, keeping the others fixed. The largest listed Chandrasekhar-mass value is $0.21$; the single lower-mass case gives $0.25$. The midpoint $m_0$ is a profile parameter, not the exact integrated nickel mass. The table is not a scan of jointly varied parameters or a general escape bound.}
\label{tab:sensitivity}
\begin{tabular}{llc}
\toprule
Parameter & Value & $f_{E}^{\rm esc}$ \\
\midrule
% BEGIN generated sensitivity-table
$^{56}$Ni sharpness $s$ & 3 (extended) & 0.21 \\
 & 9.7 (fiducial) & 0.16 \\
 & 30 & 0.15 \\
 & 100 (central) & 0.14 \\
\midrule
Source midpoint $m_0$ [$M_\odot$] & 0.3 & 0.10 \\
 & 0.6 (fiducial) & 0.16 \\
 & 0.8 & 0.19 \\
\midrule
Ejecta mass $M_{\rm ej}$ [$M_\odot$] & 1.0 (sub-Ch) & 0.25 \\
 & 1.4 (Ch, fiducial) & 0.16 \\
\midrule
e-folding velocity $v_e$ [km\,s$^{-1}$] & 2200 & 0.10 \\
 & 2700 (fiducial) & 0.16 \\
 & 3200 & 0.20 \\
% END generated sensitivity-table
\bottomrule
\end{tabular}
\end{table}

The logistic midpoint is not exactly the integrated nickel mass. For example, the $s=3$, $m_0=0.6\,M_\odot$ row contains $M_{\rm Ni}^{\rm tot}=0.622\,M_\odot$, while the fiducial row contains $0.6003\,M_\odot$. Changing sharpness therefore changes both the source shape and its integrated mass. The results describe the profiles actually scanned.

Within the instantaneous positron-only model, an excess decline $\Delta S$ above the trapping slope, sustained for an interval $\Delta t$, implies
\begin{equation}
 \frac{f_E^{\rm dep}(t+\Delta t)}{f_E^{\rm dep}(t)}
 =\exp\!\left[-\frac{\Delta S\,\Delta t}
 {\left(2.5/\ln10\right)100\,\mathrm{d}}\right],
 \label{eq:decline_interval}
\end{equation}
where $\Delta S$ is the numerical decline in magnitudes per $100\,\mathrm{d}$. This determines a ratio of retained fractions; an absolute escape fraction also needs an initial retained fraction. The optical decline of about $1.4\,\mathrm{mag}/100\,\mathrm{d}$ measured for SN~2000cx covers $+360$ to $+480\,\mathrm{d}$ after maximum. Its increasing near-infrared contribution shows why optical bands alone cannot determine bolometric deposition or an absolute positron escape fraction \cite{sollerman/2004}.

\subsection{Source term for Galactic
\texorpdfstring{$511\,\mathrm{keV}$}{511 keV} models}
\label{subsec:res_511}

\begin{figure}[t]
\centering
\includegraphics[width=0.78\textwidth]{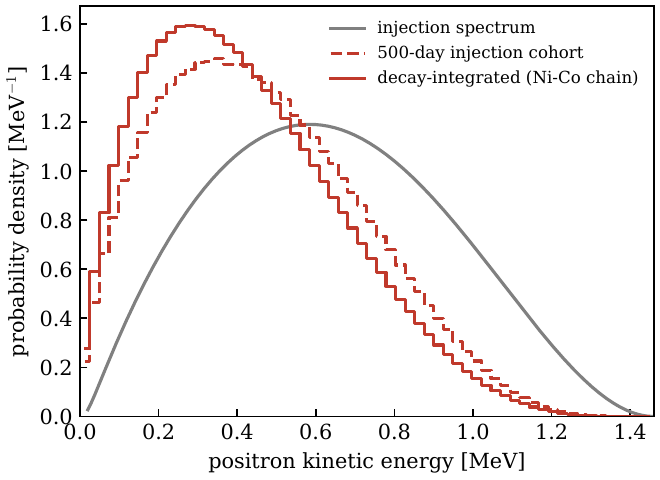}
\caption{Unit-area injection and escaping boundary-energy spectra in the fixed-pitch streaming model. The dashed curve describes the $500\,\mathrm{d}$ injection cohort; the solid escaping curve is integrated over the nickel-to-cobalt decay chain. Their mean residual energies are $0.46$ and $0.42\,\mathrm{MeV}$, respectively. The integrated curve's absolute normalization is about $3.7\times10^{52}$ escaping positrons per event. Interstellar propagation is not included.}
\label{fig:source}
\end{figure}

For the cohort injected at $500\,\mathrm{d}$, escaping positrons have a number-weighted mean residual energy of $0.46\,\mathrm{MeV}$ in the fixed-pitch streaming model. This is below the $0.636\,\mathrm{MeV}$ mean of the numerical injection grid. The median is $0.44\,\mathrm{MeV}$ and the central $68\%$ interval is approximately $0.20$--$0.73\,\mathrm{MeV}$. Oblique and inward trajectories lose energy along their longer paths. Figure~\ref{fig:source} compares the unit-area shapes of the injection, cohort, and decay-integrated boundary spectra. The energy distribution at the ejecta boundary is relevant to subsequent transport, thermalization, and annihilation in the Galactic medium \cite{jokipii/1966,strong/2007,jean/2006,knodlseder/2005,siegert/2016,prantzos/2011}; that subsequent evolution is not calculated here.

Galactic source calculations also need the decay-integrated normalization. With the approximate positron branching fraction $b_+=0.19$ adopted for this calculation, the total number emitted per event is $N_+=b_+M_{\rm Ni}^{\rm tot}/(56m_u)\simeq2.4\times10^{54}$ for the fiducial nickel mass, where $m_u$ is the atomic mass unit. The late-time cobalt-only weighting gives
\begin{equation}
 \bar P_{\rm esc}=\frac{1}{\tau_{\rm Co}}\int_0^\infty
 e^{-t/\tau_{\rm Co}}P_{\rm esc}(t)\,dt.
 \label{eq:integrated_escape}
\end{equation}
It differs from the instantaneous $P_{\rm esc}(500\,\mathrm{d})\simeq0.21$, because decay strongly weights earlier injection. The cobalt-only integral gives $\bar P_{\rm esc}\simeq0.014$, or about $3.4\times10^{52}$ escaping positrons per event. Including production of cobalt from the initial nickel gives the normalized weight
\begin{equation}
 w_{\rm decay}(t)=\frac{e^{-t/\tau_{\rm Co}}-e^{-t/\tau_{\rm Ni}}}
 {\tau_{\rm Co}-\tau_{\rm Ni}}.
 \label{eq:chain_weight}
\end{equation}
This raises the integrated number fraction to about $0.015$, corresponding to $3.7\times10^{52}$ escaping positrons for the adopted normalization. The number-weighted integrated mean residual energy is $0.42\,\mathrm{MeV}$, distinct from the $0.46\,\mathrm{MeV}$ mean of the $500\,\mathrm{d}$ cohort.

The absolute boundary-energy source per event is
\begin{equation}
 \frac{dN_{\rm esc}}{dE_b}=N_+\int_0^\infty
 w_{\rm decay}(t)\,\frac{dP_{\rm esc}}{dE_b}(t)\,dt,
 \label{eq:boundary_source}
\end{equation}
where $E_b$ is the untransformed kinetic-energy variable of the trajectory model~\eqref{eq:stream_traj}, evaluated at the boundary, and $dP_{\rm esc}/dE_b$ integrates to the cohort number-escape probability. The resulting $dN_{\rm esc}/dE_b$ is not a fully transformed Galactic-frame spectrum. Direct reuse inherits the model's approximate kinematics; a consistent handoff requires the escaping angle information and frame conversion. Figure~\ref{fig:source} compares the integrated source shape with the injection spectrum and the $500\,\mathrm{d}$ cohort; each curve has unit area. The quoted per-event yield applies to the specified source, stopping law, and fixed-pitch streaming prescription, not to a population average over explosion and field models.

\section{Comparison with other supernova timescales}
\label{subsec:timescales}
The optically thick photospheric phase is followed by a nebular phase as the expanding ejecta becomes transparent. Cobalt-56 decay produces excited iron-56 through positron emission or electron capture, followed by nuclear de-excitation. The adopted 2011 evaluated decay scheme gives approximate branching fractions of $19.7\%$ and $80.3\%$, respectively \cite{nndc}:
\begin{align*}
 ^{56}_{27}\mathrm{Co}&\rightarrow{}^{56}_{26}\mathrm{Fe}^*+e^++\nu_e,
 &^{56}_{26}\mathrm{Fe}^*&\rightarrow{}^{56}_{26}\mathrm{Fe}+\gamma,\\
 ^{56}_{27}\mathrm{Co}+e^-&\rightarrow{}^{56}_{26}\mathrm{Fe}^*+\nu_e,
 &^{56}_{26}\mathrm{Fe}^*&\rightarrow{}^{56}_{26}\mathrm{Fe}+\gamma.
\end{align*}
The emitted $\gamma$-rays become increasingly transparent to the ejecta, but a small deposited fraction can still compete with positron heating because the decay puts much more energy into photons. The photon transparency time and the epoch of positron heating dominance must therefore be distinguished.

The column-crossing time $t_{\rm cross}$ presented in this work corresponds to the late-time nebular phase and is one of several timescales in the evolution of the light curve. It is useful to see how this timescale compares with other definitions. Table~\ref{tab:timescales} collects the comparison. The $^{56}\mathrm{Ni}$ and $^{56}\mathrm{Co}$ mean lifetimes, $\tau_{\rm Ni}=8.8\,\mathrm{d}$ and $\tau_{\rm Co}=111.4\,\mathrm{d}$, set the radioactive input; the photospheric diffusion time $t_{\rm diff}\sim15$--$20\,\mathrm{d}$ (the Arnett peak-epoch scale for optical-continuum photon diffusion \cite{arnett/1979,jeffery/1999}) sets when the light curve first responds to the instantaneous deposition rate; and $t_{\rm cross}$ (Section~\ref{subsec:res_crossing}) sets when the outward ejecta column falls to the positron stopping column. A natural comparison partner for $t_{\rm cross}$ is the $\gamma$-ray trapping time $t_{\gamma}$: it probes the same stratified density profile~\eqref{eq:rho_exp}, and its optical depth scales as $t^{-2}$, exactly like the column $\Sigma_{\rm out}\propto t^{-2}$ of Eq.~\eqref{eq:Sigma_out}; the difference between the two problems is only the attenuation column, $1/\kappa_{\gamma}$ for the photons versus the stopping column $\mathcal I(E)$ for the positrons. Using $\kappa_{\gamma}$ for the effective Compton opacity corresponding to $^{56}\mathrm{Co}$ decay $\gamma$-rays and integrating the radial column through the same exponential profile,
\begin{equation}
    \tau_{\gamma}(t)=\kappa_{\gamma}\int_{0}^{v_{\max}}\rho(v,t)\,t\,dv
    \simeq\kappa_{\gamma}v_{e}\,\rho_{c}(t)\,t
    =\frac{\kappa_{\gamma}v_{e}\,\rho_{c,0}t_{\rm ref}^{3}}{t^{2}},
    \label{eq:tau_gamma}
\end{equation}
using $\int_{0}^{v_{\max}}e^{-v/v_{e}}dv\simeq v_{e}$ for $v_{\max}\gg v_{e}$. Setting $\tau_{\gamma}(t_{\gamma})=1$ and eliminating $\rho_{c,0}t_{\rm ref}^{3}$ with Eq.~\eqref{eq:mass_norm} and $\mathcal I_{v}(v_{\max})\simeq2v_{e}^{3}$ (valid here since $v_{\max}/v_{e}\simeq11$) gives
\begin{equation}
    t_{\gamma}=\left(\frac{\kappa_{\gamma}M_{\rm ej}}{8\pi v_{e}^{2}}
    \right)^{1/2},
    \label{eq:tgamma}
\end{equation}
the same $(M_{\rm ej}/v_{e}^{2})^{1/2}$ structure as the crossing-time scaling of Section~\ref{subsec:collisional}, with $\kappa_{\gamma}$ playing the role of $1/\mathcal I(E)$. Indeed, comparing Eq.~\eqref{eq:tgamma} with Eq.~\eqref{eq:tcross} evaluated at the center gives directly $t_{\rm cross} (E,0)/t_{\gamma}\simeq[\,1/(\kappa_{\gamma}\mathcal I(E))\,]^{1/2}$, so the ratio of the two epochs is fixed by the ratio of the two attenuation columns alone. For our fiducial ejecta ($M_{\rm ej}=1.4\,M_{\odot}$, $v_{e}=2700\,\mathrm{km\,s^{-1}}$) and a representative $\kappa_{\gamma}=0.03\,\mathrm{cm^{2}\,g^{-1}}$ \cite{jeffery/1999}, Eq.~\eqref{eq:tgamma} gives $t_{\gamma}\simeq78\,\mathrm{d}$, with $t_{\gamma}\sim60$--$90\,\mathrm{d}$ over the plausible range $\kappa_{\gamma}\simeq0.02$--$0.04\,\mathrm{cm^{2}\,g^{-1}}$.

This is the radial center-to-boundary transparency scale in a grey absorption approximation. It is not the source- and angle-averaged $\gamma$-ray escape time inferred from deposition histories, and it does not establish that photon heating ends at $t_\gamma$. Those quantities depend on the radioactive source distribution and the photon transport \cite{jeffery/1999,sharon-kushnir/2020}. The comparison here concerns the different attenuation columns in the same density profile.

\begin{table}
\centering
\caption{Nebular-phase timescales for the fiducial ejecta
($M_{\rm ej}=1.4\,M_{\odot}$, $v_{e}=2700\,\mathrm{km\,s^{-1}}$), ordered from shortest to longest. $t_{\rm cross}$ is velocity-stratified (Table~\ref{tab:tcross}); the range spans the representative outer shell at $10000\,\mathrm{km\,s^{-1}}$ to the center, with the middle half of the nickel mass at $350$--$550\,\mathrm{d}$. The diffusion time characterizes the earlier photospheric phase.}
\label{tab:timescales}
\begin{tabular}{lcl}
\toprule
Timescale & Value & Physical role \\
\midrule
$\tau_{\rm Ni}$ & 8.8 d & $^{56}$Ni mean lifetime (radioactive input) \\
$t_{\rm diff}$ & $\sim15$--$20$ d & photospheric photon-diffusion (Arnett) time \\
$t_{\gamma}$ & $\sim60$--$90$ d & $\gamma$-ray trapping time, Eq.~\eqref{eq:tgamma} \\
$\tau_{\rm Co}$ & 111.4 d & $^{56}$Co mean lifetime (positron/$\gamma$-ray input) \\
$t_{\rm cross}$ & $150$--$970$ d & positron column crossing (this work) \\
\bottomrule
\end{tabular}
\end{table}

The characteristic ordering is $\tau_{\rm Ni}<t_{\rm diff}<t_\gamma\lesssim\tau_{\rm Co}<t_{\rm cross}$ for the shells listed here. The shortest positron crossing times, about $150\,\mathrm{d}$ in the outer nickel-bearing layers, are comparable to the cobalt mean lifetime. The shells containing the middle half of the nickel mass cross at about $350$--$550\,\mathrm{d}$. Both the photon optical depth and positron column dilute as $t^{-2}$, but the stopping column, about $0.3$--$0.9\,\mathrm{g\,cm^{-2}}$ for the representative energies, is much smaller than the grey photon attenuation column $1/\kappa_\gamma\simeq30\,\mathrm{g\,cm^{-2}}$. This separates the column-parity scales. It does not imply complete positron trapping before parity: finite flight times and the low-density outer source produce an escaping tail, as discussed in Section~\ref{subsec:collisional}.

Mera~Evans~et~al. calculate positron and photon transport for several explosion models and prescribed magnetic configurations, reporting decay-integrated number-escape fractions from below $0.01\%$ to $5.99\%$ \cite{mera-evans/2022}. Their $6$--$20\%$ estimate concerns the possible contribution of Type Ia supernovae to Galactic positrons, not a per-event ejecta escape fraction. Their integrated number fractions cannot be compared directly with our $500\,\mathrm{d}$ injection-cohort energy fractions. A comparison would require the same decay weighting, explosion structure, and trajectory physics. Our restricted mass scaling is conditional on holding the dimensionless density structure fixed and is not a universal ordering across explosion classes.

The boundary-energy distribution is a second output of the specified transport problem. Earlier calculations also report escaping spectra \cite{milne/1999,mera-evans/2022}. Here the cohort and decay-integrated spectra show how the finite ejecta column modifies injection. Using this source in Galactic $511\,\mathrm{keV}$ models requires a separate interstellar propagation calculation and an event rate with the relevant explosion and field distribution \cite{siegert/2016,prantzos/2011}.

Several approximations limit the physical interpretation. The tangled endpoint imposes zero escaped energy, and its number closure is not a diffusion solution. The streaming endpoint holds pitch fixed and neglects magnetic focusing, mirroring, multiple scattering, range straggling, and collective plasma feedback. Kinetic particle-in-cell simulations show that lepton-driven instabilities can generate magnetic fields and confinement in radioactive-transient plasmas \cite{desai/2025}; that mechanism is not described by a prescribed topology. We retain homologous advection in the trajectory geometry but do not include a relativistically consistent treatment of local collision frames or expansion work. The luminosity calculation further assigns each cohort's retained energy to its injection epoch, rather than to the actual deposition times \cite{kushnir-waxman/2020}. Finally, the spherical exponential density and one-at-a-time structural variations do not cover clumping, asymmetry, or simultaneous parameter changes. The reported fractions and slopes are predictions of this reduced model and do not provide an upper bound for general ejecta.

\section{Summary and conclusions}
\label{sec:conclusions}
We have formulated positron escape as a finite-domain transport problem in which the stopping column is compared with the material column between the radioactive source and the ejecta boundary. In homologous expansion, the column ratio $\mathcal R$ grows as $t^2$ and defines an analytic, shell-dependent crossing scale. For the adopted W7-like exponential structure, the spectrum-folded scale decreases from about $970\,\mathrm{d}$ at the center to $152\,\mathrm{d}$ at $10000\,\mathrm{km\,s^{-1}}$. The middle half of the nickel mass reaches column parity at about $350$--$550\,\mathrm{d}$. This stratification explains why a single transparency epoch cannot describe the whole radioactive source. The crossing scale is a snapshot diagnostic; the expanding medium and finite flight time still determine whether an individual trajectory escapes.

The combing parameter $f_{\rm comb}$ describes a prescribed interpolation between an imposed trapping endpoint and fixed-pitch radial streaming. It allows the role of trajectory geometry to be distinguished from the column-density scaling without deriving a magnetic field configuration. The energy-escape fractions and decline rates quoted at the two endpoints do not depend on the interpolation at intermediate $f_{\rm comb}$. They also do not depend on the shape of the schematic tangled number-escape closure, because escaped kinetic energy in that endpoint is set to zero. This separation makes the assumptions explicit: the tangled endpoint is an energy-trapping prescription, and the streaming endpoint omits focusing, mirroring, and pitch-angle scattering. Neither endpoint establishes the range of all physically possible magnetic transport.

The dependence on ejecta structure has a direct column interpretation. At fixed dimensionless velocity structure and stopping law, $t_{\rm cross}\propto(M_{\rm ej}/v_e^2)^{1/2}$, so lower mass or a larger velocity scale moves column parity to earlier epochs. The source distribution determines how much radioactive material lies behind a dense column. In the baseline fixed-pitch calculation, the cohort injected at $500\,\mathrm{d}$ has number-escape fraction $P_{\rm esc}\simeq0.21$ and energy-escape fraction $f_E^{\rm esc}\simeq0.16$. Inward trajectories encounter the dense central region and lose more energy, which helps explain why number escape and energy escape differ. The largest energy fractions among the separate Chandrasekhar-mass parameter variations reach about $0.21$, while the sampled $1.0\,M_\odot$ model gives about $0.25$. These variations show the sensitivity to the assumed structure; they do not establish a general ceiling when parameters vary jointly or the geometry changes.

The distinction between escaped number and escaped energy is also essential for interpreting the light curve. Within the instantaneous positron-only deposition approximation, the imposed trapping and streaming endpoints give decline rates of about $0.97$ and $1.05\,\mathrm{mag}/100\,\mathrm{d}$. The trapping slope is consistent with the SN~2003hv benchmark, but agreement in slope alone does not determine the magnetic topology. Residual photon heating, other radioactive isotopes, deposition delays, and spectral reprocessing affect the observed luminosity. In particular, an optical decline cannot be converted directly into an absolute positron escape fraction. The reduced calculation therefore provides a reference for the positron channel rather than a complete fit to the observed late-time energy budget.

The stopping law and the treatment of expansion are further physical inputs. The present results use a low-ionization iron-group stopping approximation; evolving ionization can change the collisional losses. Freeze-out and wavelength redistribution also affect how deposited energy appears in observed bands. A more complete calculation must couple these effects to time-dependent deposition and magnetic transport, including expansion work and consistent collision-frame kinematics. The spherical exponential profile and the separate structural variations used here delimit the interpretation of the reported fractions.

Finally, residual-energy tracking supplies the spectrum injected at the ejecta boundary. The escaping $500\,\mathrm{d}$ cohort has mean residual energy $0.46\,\mathrm{MeV}$, compared with about $0.636\,\mathrm{MeV}$ at injection. Integration over the nickel-to-cobalt chain gives about $3.7\times10^{52}$ escaping positrons per event with mean residual energy $0.42\,\mathrm{MeV}$ in the prescribed model. The cohort spectrum and the decay-integrated source describe different populations and must be distinguished. This softened boundary spectrum is an input for Galactic positron propagation and annihilation calculations. A Galactic contribution additionally requires the supernova rate, the distribution of ejecta and magnetic configurations, and the subsequent interstellar transport.

\acknowledgments

Ronaldo V. Lobato was supported by Instituto Nacional de Ci\^encia e Tecnologia em F\'{\i}sica Nuclear e Aplica\c{c}\~oes (INCT-FNA), research Project No.~464898/2014-5, and acknowledges support from Coordena\c{c}\~ao de Aperfei\c{c}oamento de Pessoal de N\'ivel Superior (CAPES), Conselho Nacional de Desenvolvimento Cient\'{\i}fico e Tecnol\'ogico (CNPq), and Funda\c{c}\~ao Carlos Chagas Filho de Amparo \`a Pesquisa do Estado do Rio de Janeiro (FAPERJ). N.G.K. thanks the Faculty of Science, Universidad de Los Andes, Colombia, for financial support through Grant No. INV-2026-244-4229.

Claude (Anthropic) assisted with English revision, manuscript revision and checks. The authors are responsible for the scientific content and its verification.

\paragraph{Data and code availability.}
The code and numerical results supporting this study are available from the corresponding author on reasonable request.

\bibliographystyle{JHEP}
\bibliography{bib}

\end{document}